\pdfoutput=1
\documentclass[journal]{IEEEtran}
\usepackage{cite}
\usepackage{amsmath,amssymb,amsfonts}
\usepackage{graphicx}
\usepackage{pdfpages}
\usepackage{stfloats}
\usepackage{textcomp}
\usepackage[T1]{fontenc}
\usepackage[utf8]{inputenc}
\graphicspath{{figs/}}
\begin{document}
\title{Aberration Correction for Transcranial Ultrasound Localization Microscopy Based on Fermat's Principle\thanks{This work has been submitted to the IEEE for possible publication. Copyright may be transferred without notice, after which this version may no longer be accessible. Manuscript received XX; revised XX; accepted XX. This work was supported in part by the Institute for Data Valorization (IVADO), in part by the Canada Foundation for Innovation under Grant 38095, in part by the Canadian Institutes of Health Research (CIHR) under Grant 452530, in part by the New Frontiers in Research Fund under Grant NFRFE-2018-01312, in part by the Natural Sciences and Engineering Research Council of Canada (NSERC) under Grants RGPIN-2019-04982 and RGPIN-2020-05276, and in part by the Canada Research Chair in neurovascular interactions. The work of A. Leconte and A. Wu was supported by scholarships from the TransMedTech Institute, the Fonds de recherche du Québec – Nature et technologies (FRQNT), and the Quebec Bio-Imaging Network (RBIQ). (Corresponding author: Jean Provost.) J. Porée, L. Caron, N. Babii, N. Ghigo, A. Leconte, B. Rauby, A. Wu, P. Xing, S. A. Lee, and J. Provost are with the Department of Engineering Physics, Polytechnique Montréal, Montréal, QC H3T 1J4, Canada (e-mail: jean.provost@polymtl.ca). B. Rauby is also with Mila – Quebec Artificial Intelligence Institute, Montréal, QC, Canada. G. Ramos-Palacios and A. F. Sadikot are with the Montreal Neurological Institute, McGill University, Montréal, QC, Canada. R. L. Rungta is with the Department of Stomatology and the Department of Neurosciences, Université de Montréal, Montréal, QC, Canada. R. L. Rungta and J. Provost are also with the Centre interdisciplinaire de recherche sur le cerveau et l'apprentissage (CIRCA), Université de Montréal, Montréal, QC, Canada.}}
\author{Jonathan Porée, Louis Caron, Naomi Babii, Nin Ghigo, Gerardo Ramos-Palacios, Alexis Leconte, Brice Rauby, Alice Wu, Paul Xing, Stephen A. Lee, Ravi L. Rungta, Abbas F. Sadikot, and Jean Provost\\}
\maketitle
\begin{abstract}
Transcranial Ultrasound Localization Microscopy (tULM) relies on the tracking and localization of microbubble (MB) echoes, which are degraded by skull-induced aberrations. We propose an aberration correction method based on Fermat's principle, in which the multilayered beamforming problem is recast as an equivalent straight-path problem parameterized by an apparent speed of sound (SoS) and a global delay. Both are estimated by a two-step coherence optimization: a spatially uniform delay (Bulk Delay Correction), then a regularized pixel-wise apparent SoS map (Fermat Beamformer), obtained by 1-D grid searches without training data. The method was evaluated on 78 transcranial acquisitions from the open-access ULMShare database (N~=~42~mice) against delay-and-sum beamforming with a calibrated probe lens (C-DAS) and compared with histology. Bulk Delay Correction alone gave small gains (up to 1.2\% per mouse), mostly in animals with a thick apparent skull. The full correction improved all five ULM metrics at the mouse level (median changes relative to C-DAS): saturation +4.3\%, median track length +1.9\%, number of tracks +2.1\%, Fourier Ring Correlation (FRC) resolution $-$2.6\% (finer), and median velocity $-$2.4\% (more slow flow detected). In six older mice with a thicker apparent skull, median gains reached 15\% for saturation and 10\% for FRC resolution. The corrected images preserved the vascular geometry observed in histology. In a 6-month-old mouse (older than the cohort), only the Fermat Beamformer removed duplicated vessels seen with C-DAS and two phase-screen correction methods, which the global metrics did not detect. The optimization takes less than 15 s per acquisition.
\end{abstract}

\section{Introduction}

\noindent \IEEEPARstart{U}{ltrasound} Localization Microscopy (ULM) images microvascular networks beyond the acoustic diffraction limit by localizing and tracking individual microbubbles (MBs) over time \cite{b1,b2}. It has been applied to the brain with resolutions below 100~\textmu{}m \cite{b3}. Transcranial ULM has been demonstrated in patients \cite{b4} and in 3D in vivo \cite{b5}. Such precision makes ULM sensitive to any error in the beamforming delays. One source of error is the probe lens, whose properties are rarely reported accurately by manufacturers \cite{b6}. A second is the skull. Its heterogeneities in density and sound speed cause phase distortion, attenuation, and mode conversion \cite{b7,b8,b9}. They degrade the resolution and shift the localized MB positions. Dynamic ULM, functional ULM, and single-capillary reporters are particularly affected because they require stable localization over time \cite{b3,b10,b11}. Although thinned-skull and open-skull preparations \cite{b12} avoid these aberrations, they are poorly suited to clinical translation and to longitudinal or large-scale studies.

Many aberration correction methods have been proposed. Some estimate the local speed of sound (SoS) \cite{b13,b14} or map it by tomographic or optimization-based methods \cite{b15,b16,b17,b18}. Hériard-Dubreuil et al. assigned one delay to each straight path through the aberrating layer, which was as accurate as an SoS map at a cost close to that of phase screens \cite{b19}. Others rely on delay optimization, time reversal, or phase-screen models \cite{b7,b20,b21,b22,b23,b24}, or on the reflection matrix \cite{b5,b25}. More recently, inverse-problem and data-driven methods were applied to contrast-enhanced ultrasound and ULM \cite{b26,b27}. In ULM, however, aberration correction is still not routinely performed, because existing approaches assume a homogeneous or layered medium, require calibration, or are too demanding for ultrafast imaging \cite{b15,b28,b29,b30}. Ray-tracing approaches, also based on Fermat's principle, require a model of the skull \cite{b29,b31}, phase-screen corrections are known to introduce mislocalization \cite{b31}, and data-driven methods can generalize poorly \cite{b29}. Phase-screen methods \cite{b26,b27} estimate per-element delays from MBs detected on the uncorrected images, i.e., from the MBs least affected by the aberration, and require phase unwrapping, which can itself introduce phase errors. Validation is also difficult. Transcranial vessels cannot readily be imaged by another modality, and evaluation relies on track-based metrics and Fourier Ring Correlation (FRC), whose limitations for ULM are discussed in \cite{b32}.

In this study, we propose a self-parameterized beamforming framework for transcranial ULM (tULM) based on Fermat's principle. Propagation from the probe to each pixel, through the coupling gel, the skull, and the brain, is modeled as a straight path with an apparent SoS and a global delay \textit{t}\textsubscript{0}, added to the calibrated lens delay. Both are estimated by maximizing channel and angular coherence, starting from delay-and-sum beamforming with a calibrated lens delay (C-DAS), with a single 1-D grid search per pixel. Unlike phase-screen methods, it does not require MB detection before the correction. It also needs no training data. We evaluated it on 78 acquisitions from the ULMShare database \cite{b33} and against histology, and we compared it with two phase-screen methods \cite{b26,b27} in a 6-month-old mouse.

\begin{figure}[!tb]
\centering\includegraphics[width=\columnwidth]{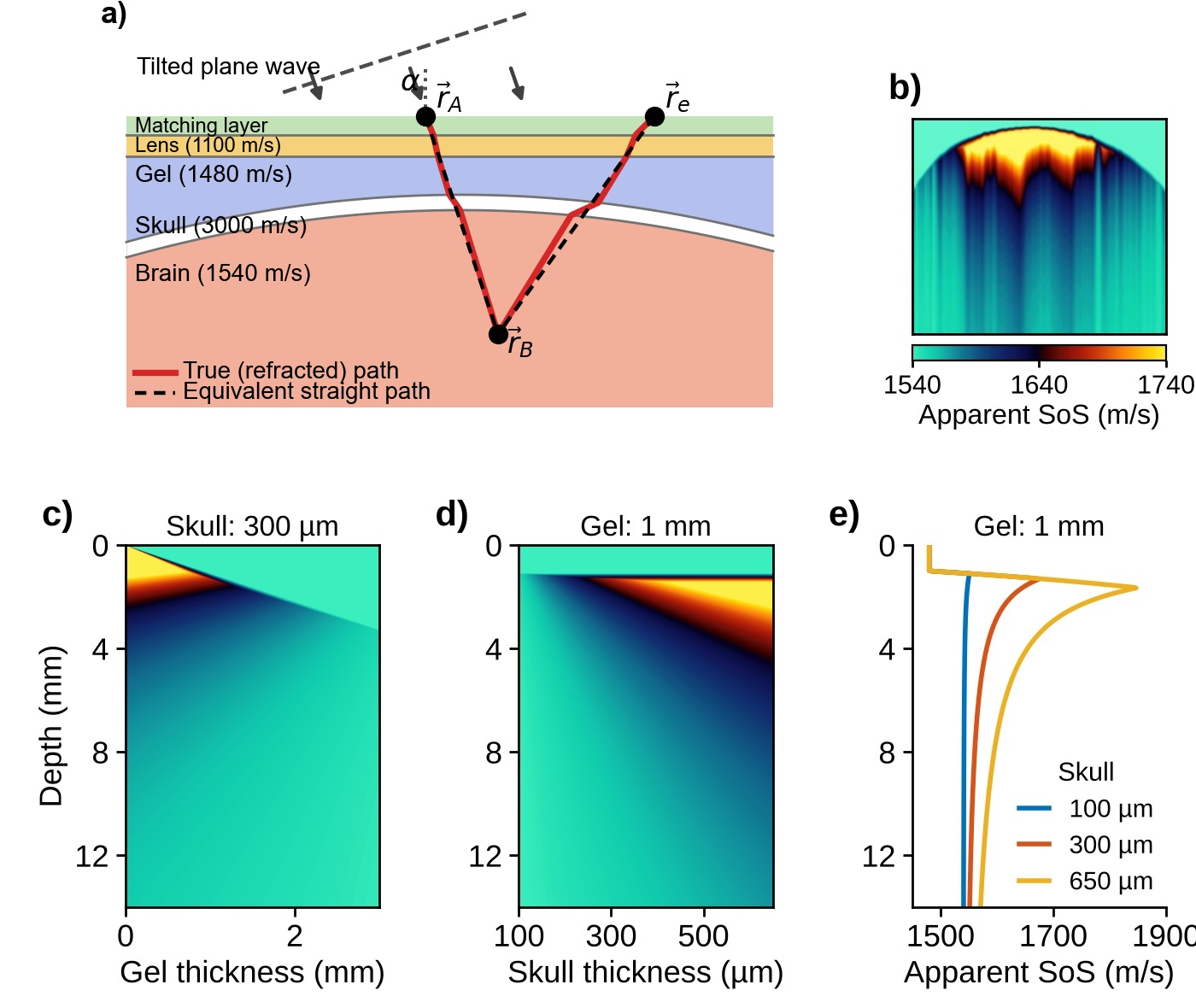}
\caption{Apparent speed of sound in the Fermat Beamformer. a) Five-layer medium (matching layer, lens, coupling gel, skull, brain). A tilted plane wave of angle $\alpha$ crosses the layers to the target; the refracted paths (red, computed with Fermat's principle) between the plane-wave entry point ${\vec{r}}_{A}$, ${\vec{r}}_{e}$ (the receiving element; both at the element surface, above the matching layer and lens) and the target ${\vec{r}}_{B}$ are each replaced by an equivalent straight path (black dashed) with a single apparent SoS. b) Simulated pixel-wise apparent SoS for a curved skull. c) Apparent SoS versus depth and gel thickness (skull: 300 \textmu{}m). d) Apparent SoS versus depth and skull thickness (gel: 1 mm). e) Depth profiles for skull thicknesses of 100, 300, and 650 \textmu{}m (gel: 1 mm). c)--e) were computed for a straight path through planar layers with \textit{c}\textsubscript{gel} = 1480, \textit{c}\textsubscript{skull} = 3000, and \textit{c}\textsubscript{tissue} = 1540 m/s.}
\end{figure}

\section{Theoretical Background}

\noindent Fermat's principle states that the path followed by a wave between two points is the one for which the time of flight is stationary (in practice, minimal). In a medium where the speed of sound \textit{c} varies with position $\vec{r}$, the time of flight \textit{T}\textit{\textsubscript{AB}} of a wave traveling from ${\vec{r}}_{A}$ to ${\vec{r}}_{B}$ along a path \textit{$\Gamma$}\textit{\textsubscript{AB}} is:
\begin{equation}
{T}_{\mathrm{AB}}=\int_{{\vec{r}}_{A}}^{{\vec{r}}_{B}} \frac{\mathrm{ds}}{c\left( \vec{r} \right)}
\end{equation}

\noindent where \textit{ds} is the arc-length element along the path (Fig. 1). The refracted path is the one that minimizes this integral. Conventional beamforming assumes a constant speed of sound \textit{c}~=~1540 m/s and a straight path:
\begin{equation}
{T}_{\mathrm{AB}}=\frac{\|{\vec{r}}_{A}-{\vec{r}}_{B}\|}{c}
\end{equation}

\noindent which defines the delay-and-sum (DAS) beamformer \cite{b28} used to recover the complex envelope $\tilde{s}\left( \vec{r} \right)$:
\begin{equation}
\tilde{s}\left( \vec{r} \right)={e}^{-j4\pi \frac{{f}_{c}}{\mathrm{c}}\vec{r}\cdot {\vec{e}}_{r}}\sum_{s}^{{N}_{s}} \sum_{e}^{{N}_{e}} {\tilde{s}}_{e}\left( {\vec{r}}_{e},{\vec{r}}_{s},\tau \right) {e}^{j2\pi {f}_{c}\tau }
\end{equation}
\begin{equation}
\tau =\frac{\|\vec{r}-{\vec{r}}_{s}\|+\|\vec{r}-{\vec{r}}_{e}\|}{c}+{t}_{\mathrm{lens}}
\end{equation}

\noindent where \textit{r}\textit{\textsubscript{e}} and \textit{r}\textit{\textsubscript{s}} are the positions of receiving element e and of transmit source s, $\tilde{s}$\textit{\textsubscript{e}}(\textit{r}\textit{\textsubscript{e}}, \textit{r}\textit{\textsubscript{s}}, $\tau$) is the in-phase/quadrature (IQ) signal received by element e for transmit s at time $\tau$, \textit{N}\textit{\textsubscript{e}} and \textit{N}\textit{\textsubscript{s}} are the numbers of elements and transmits, \textit{f}\textit{\textsubscript{c}} is the center frequency, and \textit{t}\textsubscript{lens} is the probe lens delay. For plane-wave transmissions with steering angle $\alpha$, the transmit term of $\tau$ in (4) is replaced by (z cos $\alpha$ + x sin $\alpha$)/c \cite{b34}, with r = (x, z), and the sum over s in (3) runs over the transmit angles. Through the skull, the path is refracted (Fig. 1a). It is replaced by the equivalent straight path, traveled at the apparent SoS:
\begin{equation}
\mathrm{SoS}\left( {\vec{r}}_{A},{\vec{r}}_{B} \right)=\frac{\|{\vec{r}}_{A}-{\vec{r}}_{B}\|}{{T}_{\mathrm{AB}}}
\end{equation}

\noindent Substituting \textit{c} with this apparent SoS in (3)--(4) compensates for time-of-flight errors. Note that (5) holds for one path, so the transmit and receive paths of a pixel generally have different apparent SoS. Since $c\left( \vec{r} \right)$ is unknown, the apparent SoS and an additional bulk delay are estimated from the data (Section III).

For a target below the skull, \textit{T}\textit{\textsubscript{AB}} is the sum of the transit times through the lens and matching layer, the coupling gel, the skull, and the brain (Fig. 1a). The lens and matching-layer delay is the same for all paths and is compensated by \textit{t}\textsubscript{lens} (Section III-B). The remaining excess time can be split into a part common to all paths, which a single delay \textit{t}\textsubscript{0} absorbs, and a part that varies with the length and angle of the path through the skull, which the apparent SoS captures. This apparent SoS is highest just below the skull and decreases toward the tissue value with depth, as the straight path approaches the refracted one (Fig.~1b--e). Because it depends on both the element and the pixel, the Fermat Beamformer approximates it by a single value per pixel, $\mathrm{SoS}\left( \vec{r} \right)$. Using this single value for transmit and receive neglects its dependence on the element and on the transmit angle. In a planar-layer model of the gel, skull, and brain (Fig. 1c--e), the apparent SoS varies by less than 0.5\% for incidence angles up to 25$^\circ$ (i.e., a residual one-way delay below 0.2 periods at the center frequency). This decomposition motivates the two-step estimation of Section III-D.

\section{Methods}
\subsection{In Vivo Experiments}

\noindent The method was evaluated on mouse datasets from the open-access ULMShare database \cite{b33} (Protocols 1 and 3, L22-14v probe). All procedures were approved by the Animal Care Ethics Committees of McGill University (AUP \#4532) and the University of Montreal (21-017 and 22-013). Protocol 1 mice (N = 38, aged 3--16~weeks) were anesthetized with 2\% isoflurane and received Definity MBs (Lantheus Medical Imaging, MA, USA) via the tail vein (4~\textmu{}L/g, diluted 1:50 in sterile phosphate-buffered saline). Protocol 3 mice (N~=~6, aged 8--11~weeks) were anesthetized with ketamine (50~mg/kg) and medetomidine (1~mg/kg) and received 10~\textmu{}L of undiluted Definity retro-orbitally. Further details are provided in \cite{b33}. One additional acquisition, not part of ULMShare, comes from \cite{b26} (mouse \#3, 6-month-old female). At 26 weeks, this mouse was older than the entire cohort (3--16 weeks). It was acquired through the intact skin and skull, with the same anesthesia and MB injection as in Protocol 3 (600 buffers of 500 frames at 1000 frames/s). We excluded two Protocol 1 mice with incomplete processing outputs from the quantitative analysis, which therefore comprised 78 acquisitions from 42 mice (36 from Protocol 1 and 6 from Protocol 3).

Acquisitions were performed with a Vantage scanner (Verasonics Inc., Redmond, WA, USA) and an L22-14v linear array (128~elements, 15.625~MHz, pitch 0.1~mm), using 11~tilted plane waves ($-{5}^{\circ }$ to ${5}^{\circ }$, 3~cycles) at the center frequency. Each acquisition lasted 2--5~min. A singular value decomposition (SVD) clutter filter \cite{b35} removed the first 20--30 singular vectors of each buffer (4--7.5\% of its 400--500 frames).

\begin{figure*}[!tb]
\centering\includegraphics[width=0.80\textwidth]{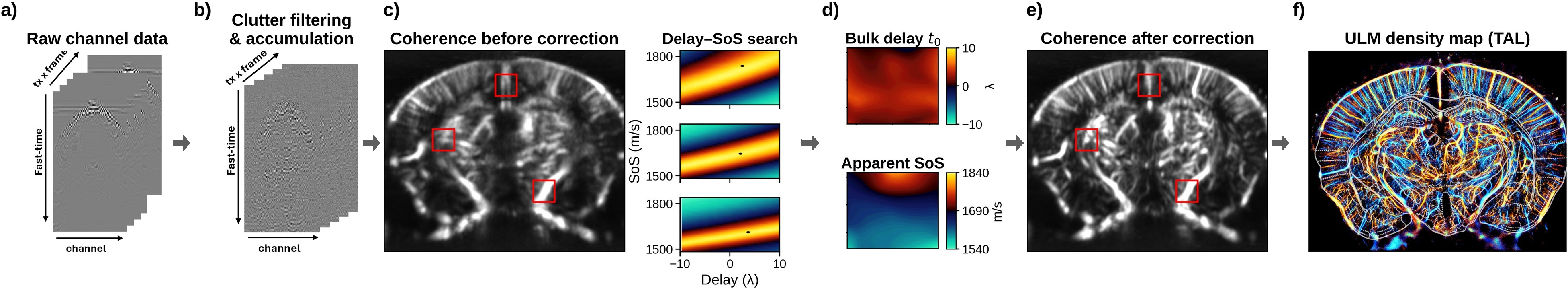}
\caption{Optimization pipeline. a) Raw channel data of one buffer. b) SVD clutter filtering and slow-time accumulation into a single MB frame. c) Coherence of the accumulated frame before correction (left) and coherence as a function of delay and SoS for the three regions of interest (ROIs), from top to bottom (red boxes; black dot: maximum). d) Estimated bulk delay \textit{t}\textsubscript{0} (top) and apparent SoS map (bottom). e) Coherence after correction. f) ULM density map reconstructed with the Tracking And Localization (TAL) algorithm \cite{b36}.}
\end{figure*}
\subsection{Reference Baseline: C-DAS}

\noindent All comparisons are made relative to DAS beamforming with a measured probe lens correction (C-DAS). The lens delay is:
\begin{equation}
{t}_{\mathrm{lens}}=\frac{{h}_{\mathrm{lens}}}{{c}_{\mathrm{lens}}}+\frac{{h}_{\mathrm{match}}}{{c}_{\mathrm{match}}}
\end{equation}

\noindent where \textit{h} and \textit{c} are the thicknesses and sound speeds of the lens and matching layer. Calibration followed \cite{b6} and yielded a lens delay of 0.20~\textmu{}s (manufacturer specification: 0.44~\textmu{}s). This calibration is independent of the proposed method and is done once per probe. The corrections below address only the additional error introduced by the skull.
\subsection{Fermat Beamformer}

\noindent The Fermat Beamformer replaces \textit{c} with a pixel-wise apparent $\mathrm{SoS}\left( \vec{r} \right)$ and adds a spatially uniform delay t\textsubscript{0}. For a plane wave of steering angle $\alpha$, the beamformed signal and the delay of a pixel r = (x, z) received by the element at x\textsubscript{e} are:
\begin{equation}
\tilde{s}\left( \vec{r} \right)={e}^{-j4\pi \frac{{f}_{c}}{\mathrm{SoS}\left( \vec{r} \right)}\vec{r}\cdot {\vec{e}}_{r}}\sum_{s}^{{N}_{s}} \sum_{e}^{{N}_{e}} {\tilde{s}}_{e}\left( {\vec{r}}_{e},{\vec{r}}_{s},{\alpha }_{r},\tau \right) {e}^{j2\pi {f}_{c}\tau }
\end{equation}
\begin{equation}
\tau =\frac{x\sin {\alpha }_{r}+{z}_{r}\cos {\alpha }_{r}}{\mathrm{SoS}\left( \vec{r} \right)}+\frac{\sqrt{{\left( x-{x}_{e} \right)}^{2}+{z}_{r}^{2}}}{\mathrm{SoS}\left( \vec{r} \right)}+{t}_{\mathrm{lens}}+{t}_{0}
\end{equation}

\noindent where the pixel depth and the steering angle are rescaled as:
\begin{equation}
{z}_{r}=\mathrm{SoS}\left( \vec{r} \right)\left( \frac{z}{c}-\frac{{t}_{0}}{2} \right), \sin {\alpha }_{r}=\frac{\mathrm{SoS}\left( \vec{r} \right)}{c}\sin \alpha
\end{equation}

The depth rescaling keeps the vertical travel time of each pixel, and the angle rescaling keeps the horizontal slowness imposed by the transmit delays (Snell's law). For $\alpha$ = 0, the delay of a pixel received by the element above it is ${t}_{\mathrm{lens}} + 2z/c$ for any ${t}_{0}$ and $\mathrm{SoS}\left( \vec{r} \right)$. The correction therefore changes the curvature of the delay law and leaves the position of the targets unchanged. With $\mathrm{SoS}\left( \vec{r} \right)$ = c and t\textsubscript{0} = 0, (8) reduces to the DAS delay of Section II. The generalization to virtual sources is given in Supplementary Section S-I.
\subsection{Two-Step Coherence Optimization}

\noindent Note that the optimization estimates the effective parameters of the equivalent model, t\textsubscript{0} and $\mathrm{SoS}\left( \vec{r} \right)$, i.e., a global delay and a pixel-wise apparent SoS map that maximize the beamforming coherence. They should not be read as physical properties of the skull.

\textit{Coherence metrics:} The channel coherence factor \cite{b37} and the angular coherence factor \cite{b38} are defined as:
\begin{equation}
\mathrm{CF}\left( \vec{r} \right)=\frac{{\left| \sum_{s} {B}_{s} \right|}^{2}}{{N}_{s}\sum_{s} \sum_{e} {\left| {s}_{e,s} \right|}^{2}}
\end{equation}
\begin{equation}
\mathrm{CA}\left( \vec{r} \right)=\frac{{\left| \sum_{s} {B}_{s} \right|}^{2}}{{N}_{s}\sum_{s} {\left| {B}_{s} \right|}^{2}}
\end{equation}

\noindent where s\textsubscript{e,s} is the apodized, delayed, and phase-rotated signal of element e for transmit s (the summand of (3)), B\textsubscript{s} = $\Sigma$\textsubscript{e}s\textsubscript{e,s}, and N\textsubscript{s} is the number of transmits. Both are maximal when the delays match the true time of flight. CF measures the alignment of the echoes across the receive aperture and is sensitive to the receive delays, whereas CA measures the agreement between transmits and is sensitive to the transmit delays. We therefore used their product as the optimization criterion. It is high only when both delays are correct, and it can be computed at each pixel without a reference image, as required by the pixel-wise search of Step 2. To reduce the computational cost, the SVD-filtered IQ data of each buffer are accumulated along slow time, yielding a single high-density MB frame per buffer (Fig. 2).

\textit{Step 1 (Bulk Delay Correction):} The scalar delay \textit{t}\textsubscript{0} maximizing the spatially integrated coherence is found at \textit{c}\textsubscript{0}~=~1540~m/s by a 1-D search over equivalent path lengths (delay $\times$ 1540 m/s) of $-$1 to 1 mm, which contains the delays estimated in all 78 acquisitions ($-$0.88 to $-$0.16 mm):
\begin{equation}
{t}_{0}=\operatorname*{argmax}_{t} \left\{ \int_{\Omega } \mathrm{CF}\left( \vec{r},t,{c}_{0} \right)\cdot \mathrm{CA}(\vec{r},t,{c}_{0})d\vec{r} \right\}
\end{equation}

\noindent For interpretation, \textit{t}\textsubscript{0} is converted into an apparent skull thickness (ST). Since t\textsubscript{0} changes the curvature of the delay law but not the arrival time at normal incidence (Section III-C), a skull layer of thickness h gives, to second order in the steering angle \cite{b39}, t\textsubscript{0}/2 = (h/c\textsubscript{skull})(1 $-$ c\textsubscript{skull}\textsuperscript{2}/c\textsubscript{0}\textsuperscript{2}), so that:
\begin{equation}
\mathrm{ST}=\frac{{t}_{0}}{2}{\left( \frac{1}{{c}_{\mathrm{skull}}}-\frac{{c}_{\mathrm{skull}}}{{c}_{0}^{2}} \right)}^{-1}
\end{equation}

\noindent with cskull = 2820 m/s, the longitudinal speed of sound measured in skull bone \cite{b40}.

\textit{Step 2 (Fermat Beamformer):} With \textit{t}\textsubscript{0} fixed, the apparent SoS is estimated at each pixel by a 1-D search over v = 1500, 1540, …, 1780 m/s, which includes the tissue value and the highest values estimated just below the skull (up to $\sim$1700 m/s, Fig. 5):
\begin{equation}
\mathrm{SoS}\left( \vec{r} \right)=\operatorname*{argmax}_{v}\left\{ \mathrm{CF}\left( \vec{r}, {t}_{0}, v \right)\cdot \mathrm{CA}\left( \vec{r}, {t}_{0}, v \right) \right\}
\end{equation}

\textit{Regularization:} A weighted regularization propagates reliable estimates into low-coherence regions:
\begin{equation}
\begin{split}\mathrm{SoS}_{\mathrm{reg}}=&\operatorname*{argmin}_{X}\Big\{ \int_{\Omega } W\left( \vec{r} \right){\left( X\left( \vec{r} \right)-\mathrm{SoS}_{m}\left( \vec{r} \right) \right)}^{2}\\ &+{\lambda }_{\mathrm{reg}}{\left\| \nabla X\left( \vec{r} \right) \right\|}^{2} d\vec{r} \Big\}\end{split}
\end{equation}

\noindent where $W\left( \vec{r} \right)={\operatorname*{max}}_{v}\{\mathrm{CF}\left( \vec{r},{t}_{0},v \right)\cdot \mathrm{CA}\left( \vec{r},{t}_{0},v \right)\}$ is the peak coherence. \textit{t}\textsubscript{0} and ${\mathrm{SoS}}_{\mathrm{reg}}\left( \vec{r} \right)$ are then used in (7)--(9) to beamform all frames. The only regularization hyperparameter, ${\lambda }_{\mathrm{reg}}$, sets the spatial smoothness of the map: with uniform weights, it acts as a 2-D low-pass filter (Plancherel theorem) \cite{b41}. It was set so that the full width at half maximum (FWHM) of the equivalent Hann filter is one quarter of the probe aperture (3.2 mm). The SoS estimates are reliable only where the MB signal produces a well-defined coherence maximum, and the regularization limits the impact of poorly conditioned estimates in avascular regions.
\subsection{Implementation and ULM Processing}

\noindent The algorithm was implemented in MATLAB 2022a (MathWorks, Natick, MA, USA) with an NVIDIA RTX 3090 GPU. The optimization of (12), (14), and (15) required less than 15~s of computation per acquisition (2--5 min of data). For Figs. 3--6, all conditions of an acquisition were beamformed on the same grid, restricted to the brain: from 1 mm above its top to 0.75~mm below its bottom, detected on a power Doppler image, and over 90\% of the array width (the full width when vessels reached the edge). ULM images were reconstructed with the TAL algorithm \cite{b36} (MB radius $\lambda$, the wavelength, i.e., 98.6~\textmu{}m; $\varepsilon$ = 1.4; $\tau$ = 0.6). Tracks shorter than 20~ms were discarded. Tracks were rendered on a \textit{$\lambda$}/30 $\approx$ 3.3~\textmu{}m grid by subpixel Gaussian rendering. A gamma compression of 1/3 was applied for display only. For display, tracks were labeled arterial or venous when their speed decreased or increased along the track (slope of a linear fit), and each pixel took the majority label.
\subsection{Evaluation}

\noindent \textit{Quantitative metrics:} Vascular saturation, number of tracks and track length per buffer, FRC at the 1/2-bit threshold \cite{b32,b42}, and flow velocity were computed for C-DAS, Bulk Delay Correction (\textit{t}\textsubscript{0} only), and Fermat Beamformer (\textit{t}\textsubscript{0} and ${\mathrm{SoS}}_{\mathrm{reg}}\left( \vec{r} \right)$) on 78 acquisitions from 42 mice. A decrease of FRC and of median velocity (detection of additional slow-flowing vessels) was counted as an improvement. We used the mouse as the statistical unit and averaged each metric over the planes of each animal (geometric mean). The three conditions were first compared with a Friedman test \cite{b43} (N = 42 mice, Holm correction \cite{b44} over the five metrics), followed by pairwise Wilcoxon signed-rank tests on the per-mouse log ratios, Holm-corrected over the three pairs of each metric. Effect sizes are Hodges--Lehmann medians of the per-mouse change with 95\% confidence intervals (CI). Protocol 3 and Protocol 1 mice were compared by a Wilcoxon rank-sum test and by a linear mixed-effects model with ST as a covariate. The relation between gain and ST was described by Spearman's correlation (Holm-corrected). Reproducibility was assessed on five coronal planes spaced 0.5~mm apart in three mice (mice 16--18 in ULMShare), and across 300~buffers from a single acquisition.

\textit{Comparison with phase-screen methods:} The complex-valued neural network (CNN) \cite{b26} and inverse-problem aberration correction (IPAC) \cite{b27} methods were run with their authors' code, and the resulting delay laws were applied in the same beamforming and ULM processing as the other conditions, so that only the delay law differed. Both estimate per-element delays from MBs localized on DAS images and unwrap the phases: IPAC a single law for the whole image from the brightest MBs, and the CNN one law per MB track, interpolated over the image. For Fig. 6, both methods were compared with the Fermat Beamformer on the acquisition of Fig. 4, with the same maps, regions of interest (ROIs), and profiles. White arrows in Figs. 3, 4, and 6 mark vessels that appeared duplicated (duplicates of the same vessel), blurred, or missing. They were placed visually on the C-DAS map and drawn at the same positions in all panels.

\textit{Histology:} Three Protocol 1 mice underwent histology (one was excluded: its sections could not be reliably aligned with ULM). Ten days after imaging, horseradish peroxidase (HRP) was injected via the tail vein, and free-floating 50 \textmu{}m coronal sections were stained with diaminobenzidine and digitized at 10$\times$ \cite{b45}. Volumes ($\sim$170 sections per brain) were reconstructed using rigid and similarity registration, and groups of 20 consecutive sections (1 mm) were combined into maximum-intensity projections (MIPs) weighted to approximate the probe's elevation profile. The MIPs were registered to the ULM maps via the Allen Mouse Brain Common Coordinate Framework (10~\textmu{}m, 2017). Vessel diameters were measured as the mean FWHM of up to 10 profiles perpendicular to each vessel centerline. Agreement between ULM and histological diameters was assessed using linear regression and Bland--Altman analysis, with a linear mixed-effects model estimating the bias while accounting for clustering within imaging planes.

\section{Results}
\subsection{Younger Mouse}

\noindent Fig. 3 shows a 5-week-old Protocol 1 mouse (mouse 16). Global metrics were similar across conditions (FRC: 36 \textmu{}m, 35 \textmu{}m, and 36 \textmu{}m; saturation: 42\%, 43\%, and 43\% for C-DAS, Bulk Delay Correction, and Fermat Beamformer, respectively). Local FRC and saturation differed across conditions by at most 3 \textmu{}m and 4 percentage points. In ROI 1 (shallow midline), the C-DAS profile showed two peaks approximately 330 \textmu{}m apart (two duplicates of the same vessel, white arrows), whereas the Fermat Beamformer profile showed a single peak between them, and the Bulk Delay Correction profile a broad plateau. In ROI 2 (shallow left), the FWHM values were 53 \textmu{}m, 24 \textmu{}m, and 30 \textmu{}m, and in ROI 3 (deep midline), they were 27 \textmu{}m, 24 \textmu{}m, and 26 \textmu{}m (same order). In ROI 4 (deep left), two peaks approximately 65 \textmu{}m apart were present in all conditions; the FWHM of the highest peak was 28~\textmu{}m with the Fermat Beamformer, compared with 52~\textmu{}m and 55~\textmu{}m with C-DAS and Bulk Delay Correction, respectively, where it encompassed both peaks. Other vessels, in ROIs 2--4 and in the right cortex, were blurred or missing with C-DAS (white arrows).

\begin{figure*}[!tb]
\centering\includegraphics[width=0.68\textwidth]{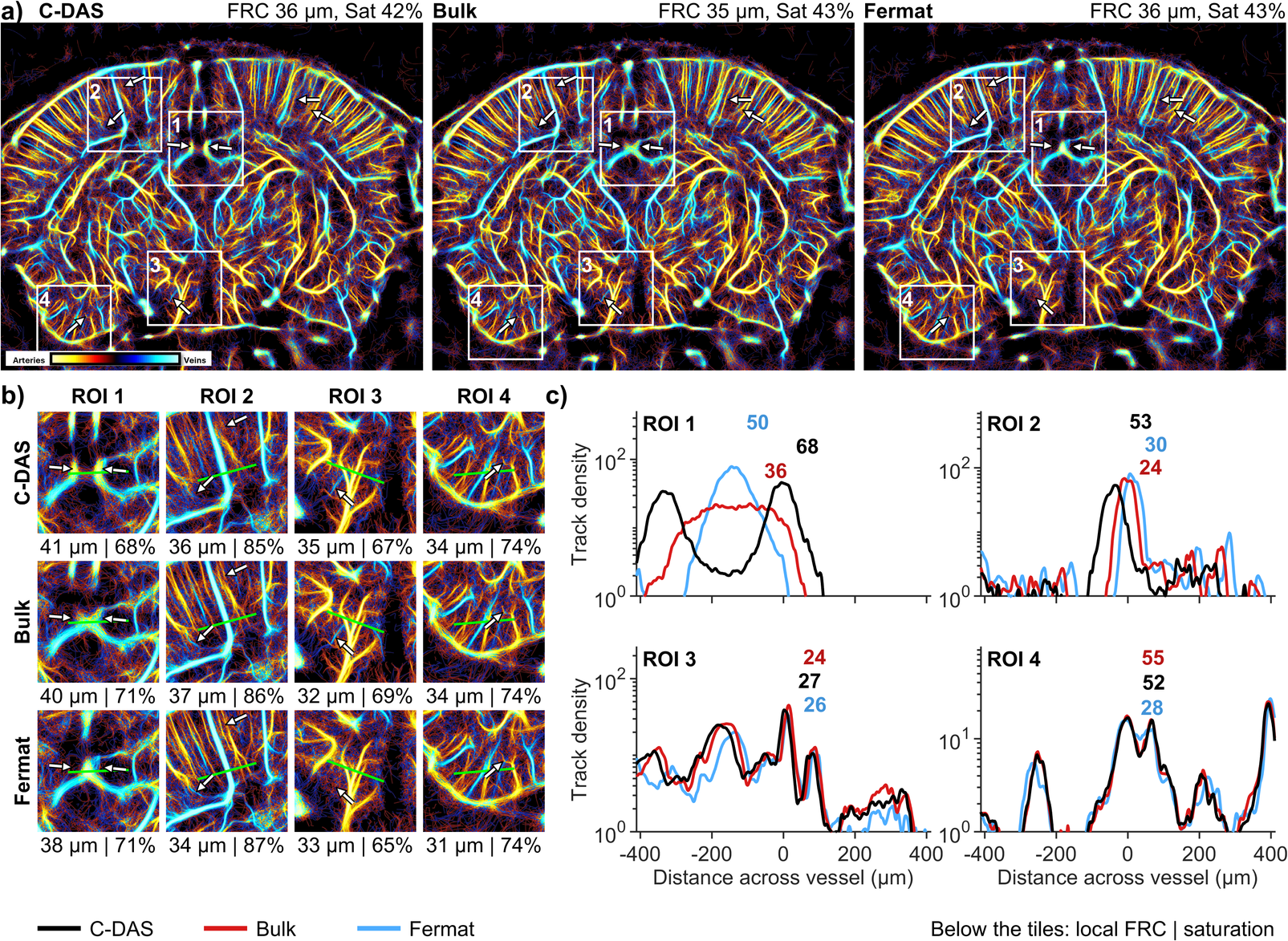}
\caption{Transcranial ULM of a 5-week-old mouse (Protocol 1, mouse 16). a) Signed ULM density maps (tracks labeled arterial, warm, or venous, cool, from their fitted acceleration; Section III-E) under C-DAS, Bulk Delay Correction, and Fermat Beamformer, with global FRC and saturation. b) Close-ups of ROIs 1--4 (1: shallow midline; 2: shallow left; 3: deep midline; 4: deep left) under C-DAS, Bulk Delay Correction, and Fermat Beamformer, placed manually, with local FRC and saturation. c) Track-density profiles (logarithmic scale) perpendicular to the vessel crossed by the green line (averaged over 21 pixels along the vessel; black: C-DAS; red: Bulk Delay Correction; light blue: Fermat Beamformer); numbers indicate the FWHM (\textmu{}m) of the highest peak within 150 \textmu{}m of the line center, measured on the linear profiles. White arrows: vessels duplicated (ROI 1), blurred, or missing with C-DAS. In the panels, Bulk and Fermat stand for Bulk Delay Correction and Fermat Beamformer.}
\end{figure*}

\begin{figure*}[!tb]
\centering\includegraphics[width=0.68\textwidth]{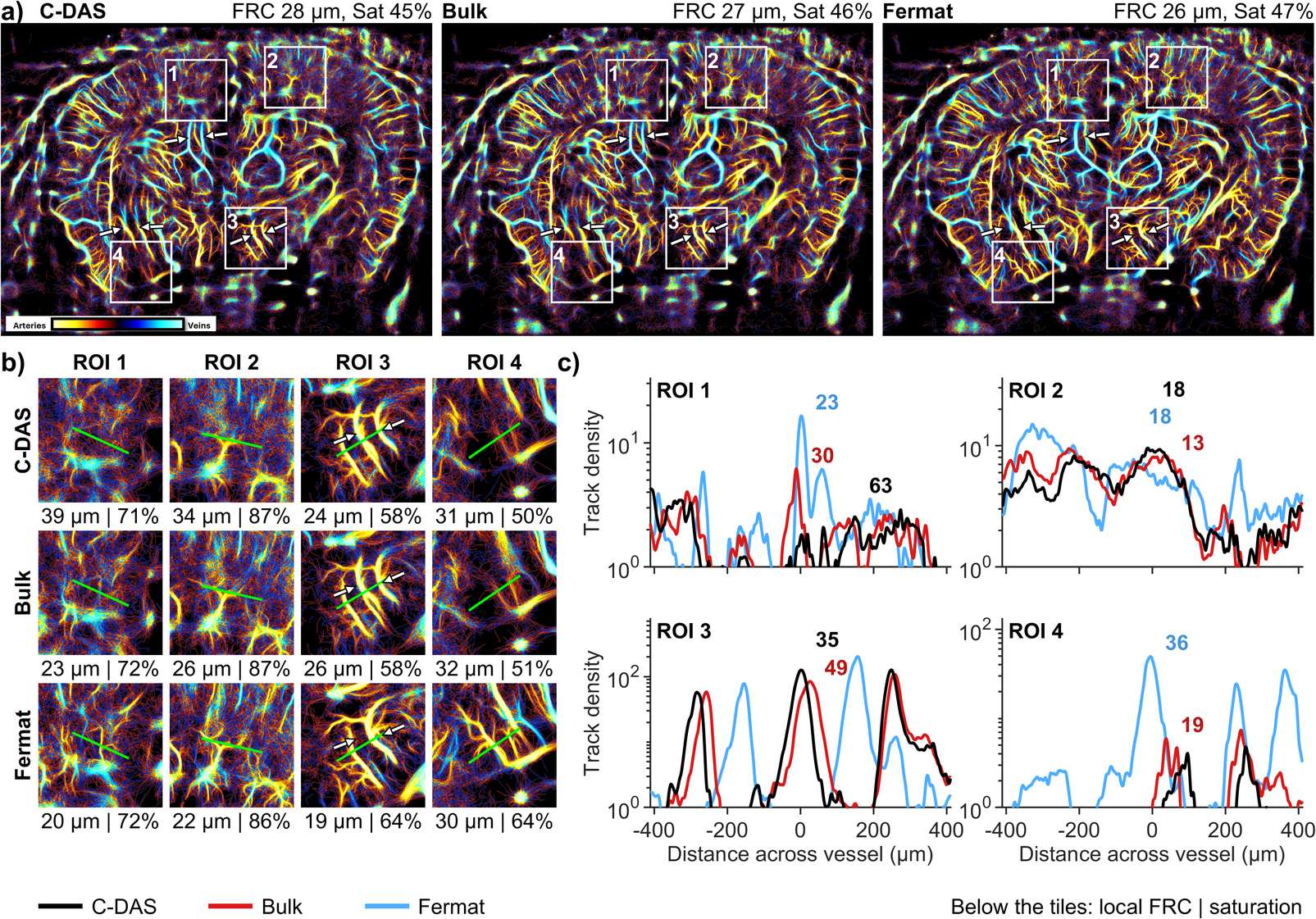}
\caption{Transcranial ULM of a 6-month-old female mouse (mouse \#3 of \cite{b26}, not part of ULMShare). Same layout as Fig. 3. ROIs (placed manually): 1, shallow left; 2, shallow right; 3, deep right; 4, deep left. White arrows: vessels duplicated with C-DAS and Bulk Delay Correction.}
\end{figure*}
\subsection{Older Mouse}

\noindent Fig. 4 shows the 6-month-old mouse. Its apparent skull thickness (175 \textmu{}m) was similar to that of the young mice of Fig. 5 (115--179 \textmu{}m). Global metrics changed little across conditions (FRC: 28 \textmu{}m, 27 \textmu{}m, and 26 \textmu{}m; saturation: 45\%, 46\%, and 47\% for C-DAS, Bulk Delay Correction, and Fermat Beamformer, respectively). Between C-DAS and Fermat Beamformer, the local FRC decreased in all four ROIs (39~$\rightarrow$~20, 34 $\rightarrow$ 22, 24 $\rightarrow$ 19, and 31 $\rightarrow$ 30 \textmu{}m), and the local saturation increased in ROIs 3 and 4 (58 $\rightarrow$ 64\% and 50~$\rightarrow$~64\%) and was unchanged in ROIs 1 and 2. In ROI 1 (shallow left), the FWHM values were 63 \textmu{}m, 30 \textmu{}m, and 23 \textmu{}m (same order). In ROI 3 (deep right), C-DAS and Bulk Delay Correction showed three parallel curved vessels with similar shapes, approximately 260 \textmu{}m apart (white arrows; C-DAS profile peaks at $-$280, 0, and +250 \textmu{}m). With the Fermat Beamformer, ROI~3 contained two vessels of distinct shapes, with profile peaks at approximately $-$150 and +150 \textmu{}m. Two other vessels, below ROI 1 and left of ROI 4, were duplicated with C-DAS and Bulk Delay Correction and single with the Fermat Beamformer (white arrows). In ROI 4 (deep left), the track density at the line center was approximately 10 times higher with the Fermat Beamformer (FWHM 36 \textmu{}m) than with the other two conditions.
\begin{figure}[!tb]
\centering\includegraphics[width=\columnwidth]{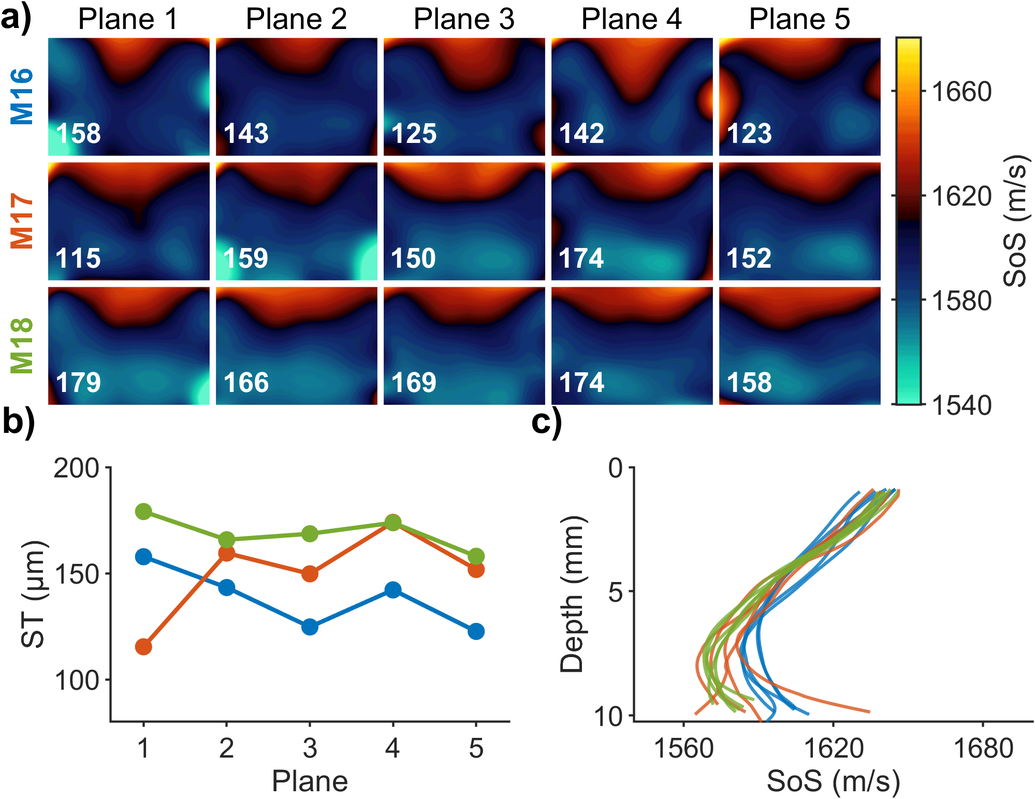}
\caption{Reproducibility across planes and animals (Fermat Beamformer; mice 16--18, Protocol 1; five coronal planes 0.5 mm apart). a) Apparent SoS maps; numbers: apparent skull thickness (ST, \textmu{}m, Eq. 13). b) ST versus plane. c) Depth profiles of the SoS maps (median over the central half of the image width). Maps are shown over the field of view common to the 15 acquisitions. The fusion of the C-DAS and Fermat Beamformer reconstructions is shown in Supplementary Fig. S1.}
\end{figure}
\begin{figure*}[!tb]
\centering\includegraphics[width=0.68\textwidth]{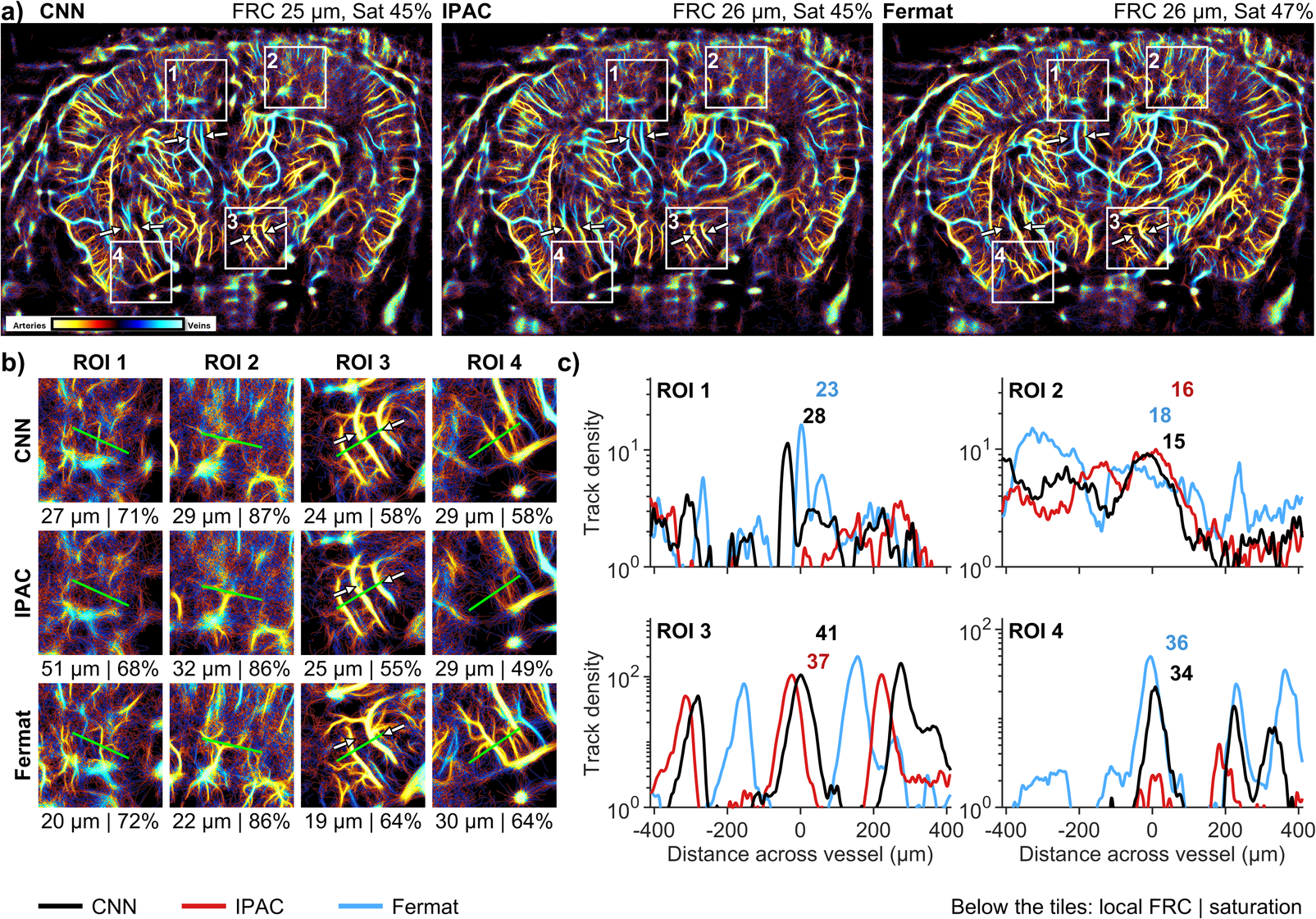}
\caption{Comparison with phase-screen methods (same acquisition and ROIs as Fig. 4). a) Signed ULM density maps reconstructed with the CNN-based method \cite{b26}, the IPAC method \cite{b27}, and the Fermat Beamformer, with global FRC and saturation. b) Close-ups and c) profiles as in Fig. 3 (black: CNN; red: IPAC; light blue: Fermat Beamformer). White arrows: same positions as in Fig. 4 (vessels duplicated with CNN and IPAC). Fermat: Fermat Beamformer.}
\end{figure*}
\begin{figure*}[!tb]
\centering\includegraphics[width=0.78\textwidth]{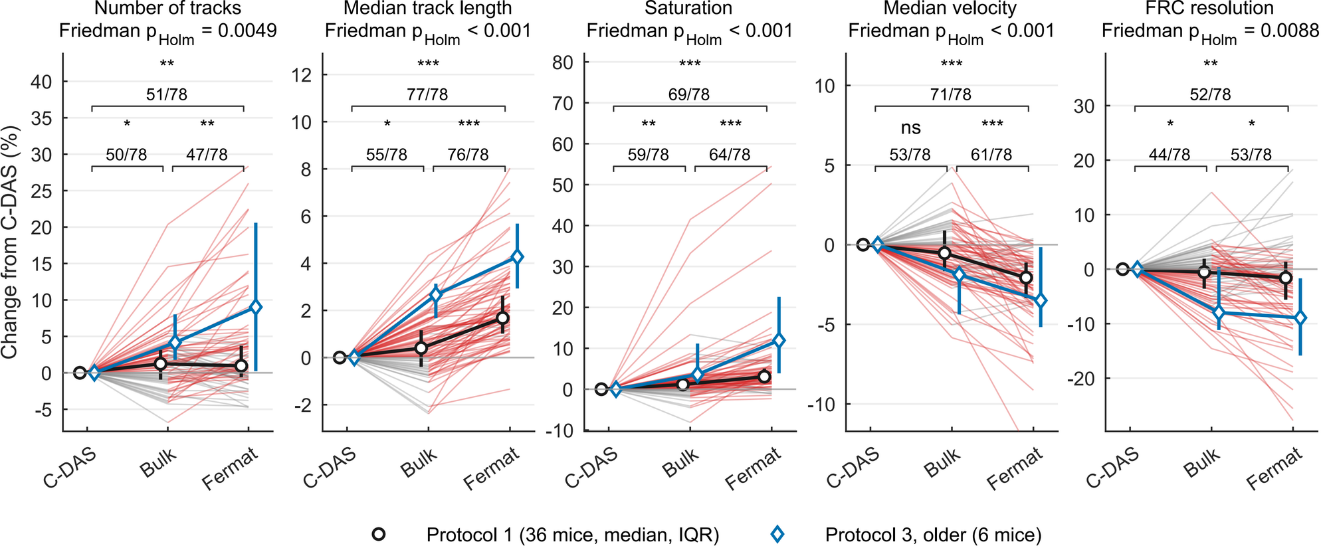}
\caption{Paired change of each metric on 78 acquisitions (N = 42 mice) across the correction steps (C-DAS, Bulk Delay Correction, Fermat Beamformer). Each line is one acquisition (change relative to C-DAS), red where the correction step improves the metric. Black circles and blue diamonds: median and interquartile range for Protocol 1 (65 acquisitions) and Protocol 3 (older mice, 13 acquisitions). Brackets: acquisitions improved (out of 78) and post hoc Wilcoxon test on the per-mouse change (N = 42 mice, Holm-corrected). Panel titles: Friedman test (Holm-corrected) (*: p < 0.05; **: p < 0.01; ***: p < 0.001; ns: not significant).}
\end{figure*}
\subsection{Reproducibility Across Planes and Animals}

\noindent Fig. 5 shows the estimated SoS maps for five coronal planes in three young mice, and Supplementary Fig. S1 shows the color fusion of C-DAS (green) and Fermat Beamformer (magenta) reconstructions. The apparent skull thickness (ST) varied across planes and mice from 115 to 179 \textmu{}m (Fig. 5a, b). In all 15 acquisitions, the SoS maps showed the structure predicted in Fig. 1: elevated values near the top of the field of view (1625--1643 m/s at 1.5 mm depth), decreasing to 1565--1592 m/s at 8 mm (Fig. 5c), with smooth variations across consecutive planes. Below 7 mm depth, the profiles varied by less than 15 m/s in 11 of the 15 acquisitions (and up to 53~m/s overall), with a median SoS of 1577 m/s (range 1567--1594~m/s). The fusion images showed mostly common structures (white). Structures brighter with the Fermat Beamformer (magenta) covered a larger fraction of the image than structures brighter with C-DAS (green) in 14 of the 15 acquisitions (median ratio: 1.4). Neither the extent of the high-SoS region nor the magenta fraction increased with ST. Across 300 buffers from a single acquisition, the variation in the SoS map remained below 1\% of its mean value.
\begin{figure}[!tb]
\centering\includegraphics[width=\columnwidth]{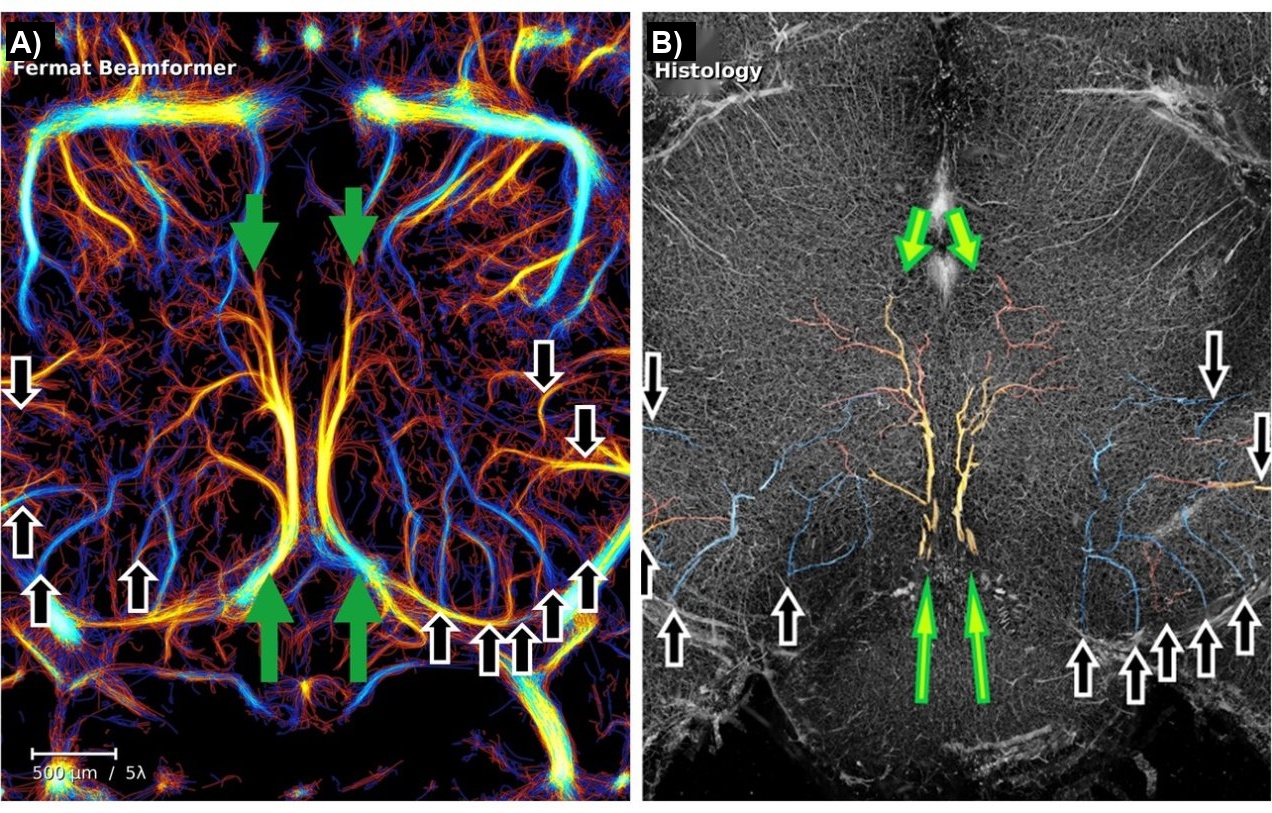}
\caption{Comparison with histology. A) ULM density map under the Fermat Beamformer and B) co-registered histological MIP (HRP staining; manually traced centerlines colored by flow direction). Green arrows: interhemispheric (top) and inferior central (bottom) vessels. White and black arrows: cortical and peripheral vessels. Scale bar: 500 \textmu{}m / 5\textit{$\lambda$}.}
\end{figure}
\begin{figure*}[!tb]
\centering\includegraphics[width=0.80\textwidth]{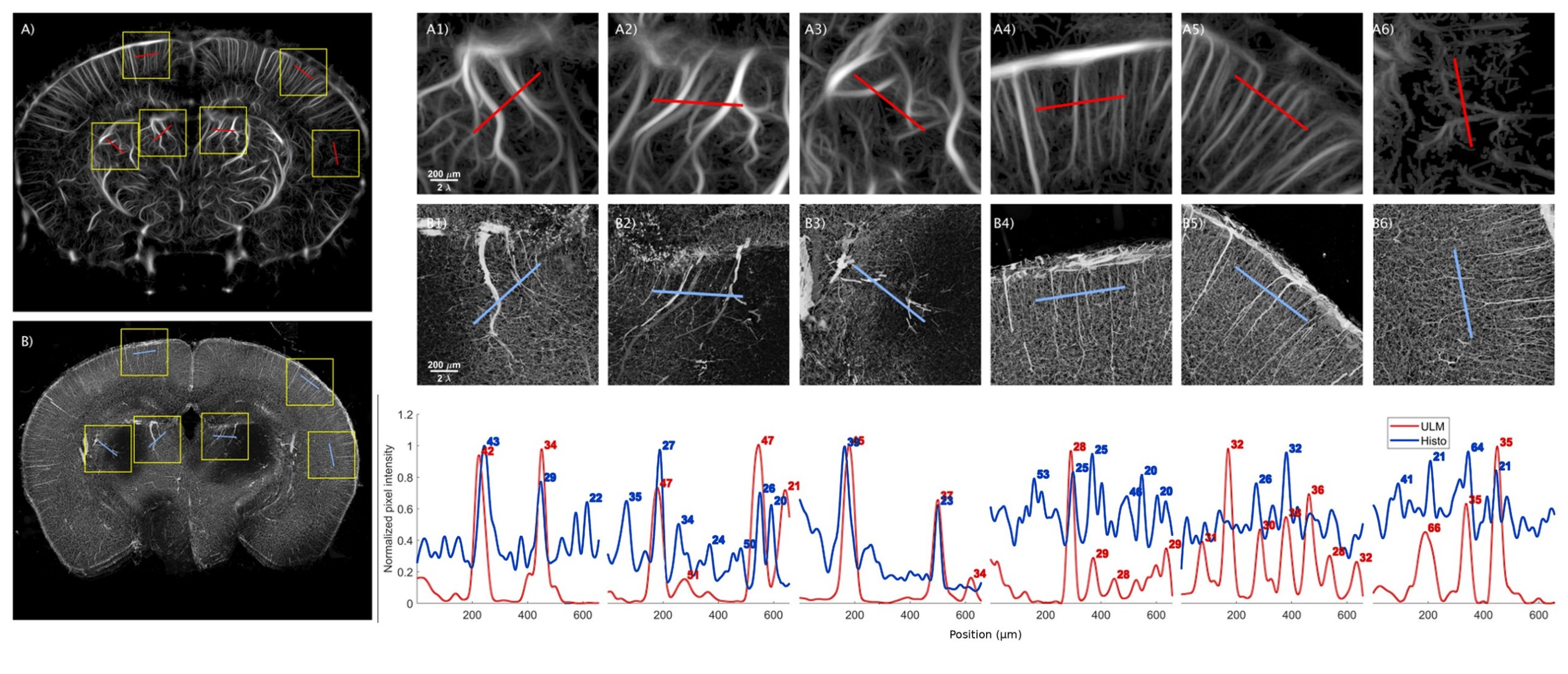}
\caption{Vessel-level comparison between ULM (Fermat Beamformer) and histology. A) ULM and B) histological MIP with six matched ROIs. A1--A6 and B1--B6: close-ups. Bottom: normalized intensity profiles along the red (ULM) and blue (histology) lines, with peak FWHM (\textmu{}m). Scale bar: 200 \textmu{}m / 2\textit{$\lambda$}.}
\end{figure*}
\begin{figure}[!tb]
\centering\includegraphics[width=0.90\columnwidth]{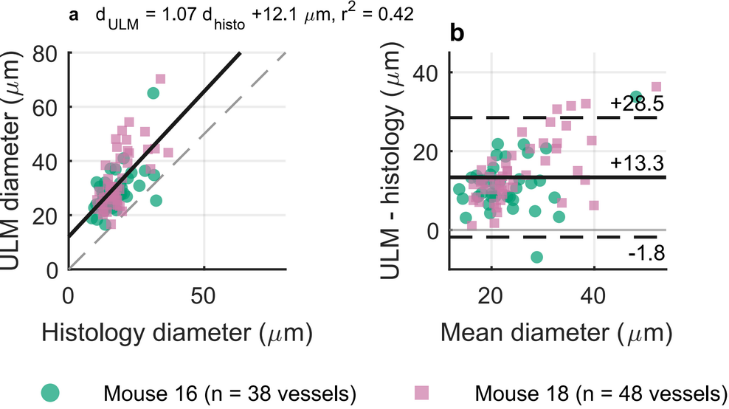}
\caption{Vessel diameter agreement between ULM (Fermat Beamformer) and histology (n = 86 vessels, 2 mice, 11 imaging planes). a) ULM versus histological diameter, with linear regression (black) and identity line (gray dashed). b) Bland--Altman plot: difference versus mean of the two measurements, with bias (solid, +13.3 \textmu{}m) and limits of agreement ($\pm$1.96 SD, dashed; $-$1.8 and +28.5 \textmu{}m).}
\end{figure}
\subsection{Comparison with Phase-Screen Methods}

\noindent The Fermat Beamformer was compared with the CNN-based \cite{b26} and IPAC \cite{b27} methods on the acquisition shown in Fig. 4 (Fig. 6). Global FRC was 25 \textmu{}m, 26 \textmu{}m, and 26 \textmu{}m and saturation 45\%, 45\%, and 47\% for CNN, IPAC, and Fermat Beamformer, respectively. Local FRC was lowest with the Fermat Beamformer in ROIs 1--3 (20 \textmu{}m, 22 \textmu{}m, and 19 \textmu{}m, versus 24--51 \textmu{}m for the phase-screen methods) and similar across all three methods in ROI 4 (29--30~\textmu{}m). Local saturation was similar in ROIs 1 and 2 (68\%--87\%) and highest with the Fermat Beamformer in ROIs 3 and 4 (64\%, versus 49\%--58\%). CNN and IPAC exhibited the same duplicated vessels as C-DAS, including the three parallel vessels of ROI 3 (white arrows), whereas the Fermat Beamformer did not.

\subsection{Statistical Analysis}

The Friedman test was significant for all five metrics (Fig. 7) (p\textsubscript{Holm} $\leq$ 0.009). Bulk Delay Correction alone improved the metrics in 44--59 of the 78 acquisitions. At the mouse level, these changes were small (per-mouse median between 0.4\% and 1.2\% in absolute value) and significant for four metrics (p\textsubscript{Holm} = 0.004--0.036) but not for velocity (p\textsubscript{Holm} = 0.09). The gain came mostly from the animals with a thick apparent skull. It was strongly correlated with ST (Spearman $\rho$ = 0.55--0.98, p\textsubscript{Holm} < 0.001) and not significant in Protocol 1 mice alone (p $\geq$ 0.06).

Adding the pixel-wise SoS (Bulk Delay Correction to Fermat Beamformer) further improved all five metrics at the mouse level: the number of tracks (47/78 acquisitions, +1.7\%; p\textsubscript{Holm} = 0.005), median track length (76/78, +1.6\%), saturation (64/78, +2.9\%), velocity (61/78, $-$2.1\%; all p\textsubscript{Holm} < 0.001), and FRC (53/78, $-$1.8\%; p\textsubscript{Holm} = 0.024). Unlike that of the bulk delay, the gain of this step did not increase with ST (|$\rho$| $\leq$ 0.24, p\textsubscript{Holm} $\geq$ 0.52), except for velocity, where the correlation was negative ($\rho$ = $-$0.42, p\textsubscript{Holm} = 0.031).

Overall, the full correction improved all five metrics at the mouse level (Fig. 7, top brackets). From C-DAS to Fermat Beamformer, the per-mouse median change was +1.9\% (95\% CI: 1.6\% to 2.3\%) for the median track length, improved in 77/78 acquisitions and 42/42 mice, and $-$2.4\% ($-$3.1\% to $-$1.7\%) for the median velocity (71/78, 38/42). Saturation increased by 4.3\% (3.0\% to 5.6\%, 69/78 acquisitions, 39/42 mice), the number of tracks by 2.1\% (0.8\% to 5.6\%, 51/78, 30/42), and FRC resolution decreased by 2.6\% ($-$4.2\% to $-$1.0\%, 52/78, 29/42). All five changes had p\textsubscript{Holm} < 0.01. In absolute terms, this corresponds to +0.62 percentage points of saturation and $-$0.64 \textmu{}m of FRC resolution (median FRC close to 33 \textmu{}m). No acquisition lost more than 5\% on any metric except FRC (7/78 acquisitions, worst case 18\%), and the acquisitions degraded for the number of tracks or FRC did not differ in ST from the improved ones (p = 0.08 and 0.89).

The six Protocol 3 mice (13 acquisitions) were older than the Protocol 1 mice (8--11 weeks vs. a median of 5 weeks) and had a thicker apparent skull (median ST 194 vs. 105 \textmu{}m, p = 0.003). Their gains from C-DAS to Fermat Beamformer were larger than in Protocol 1 (Fig. 7, blue): +15.0\% vs. +3.7\% for saturation, $-$10.0\% vs. $-$2.1\% for FRC, +4.1\% vs. +1.7\% for the median track length, and +8.4\% vs. +1.5\% for the number of tracks (per-mouse medians). FRC improved in 12/13 Protocol 3 acquisitions and in 40/65 Protocol 1 acquisitions. With six mice, the between-protocol difference was significant for the median track length (rank-sum p\textsubscript{Holm} = 0.033) but not for the other metrics (p\textsubscript{Holm} $\geq$ 0.12). In a linear mixed-effects model, the larger gains of Protocol 3 for saturation and FRC persisted after adjustment for ST (+9.9 and $-$6.9 percentage points of relative change, p < 0.001 and p = 0.044). Across all mice, the gain of the full correction increased with ST for the number of tracks, median track length, and saturation ($\rho$ = 0.55, 0.61, and 0.47, p\textsubscript{Holm} $\leq$ 0.005), but not for velocity and FRC (p\textsubscript{Holm} = 0.22).

\subsection{Comparison with Histology}

\noindent Fig. 8 compares the Fermat Beamformer reconstruction with the co-registered histological MIP over the same field of view (3.76~$\times$~4.71 mm). The main vascular structures were recovered at positions consistent with histology, without geometric distortion. The two interhemispheric vessels (top green arrows) and the two inferior central vessels (bottom green arrows) were resolved as two distinct vessels, as traced in histology, and the cortical and peripheral vessels (white and black arrows) were found at corresponding positions.

Across six ROIs (Fig. 9), the main vessels identified in ULM were found in histology at corresponding positions. ULM FWHM ranged from 21 to 66~\textmu{}m and histological FWHM from 20 to 64~\textmu{}m along these profiles.

Over 86 matched vessels from two mice (mice 16 and 18 in ULMShare) and 11 imaging planes (Fig. 10), ULM and histological diameters were moderately correlated (Pearson r = 0.65, \textit{r}\textsuperscript{2}~=~0.42; \textit{d}\textsubscript{ULM}~=~1.07\,\textit{d}\textsubscript{histo}~+~12.1~\textmu{}m). The Bland--Altman bias was +13.3~\textmu{}m (95\% CI 11.7--15.0~\textmu{}m; \textit{p}~<~0.001), with limits of agreement from $-$1.8~\textmu{}m (95\% CI $-$4.7 to 1.1) to +28.5~\textmu{}m (25.6 to 31.4). A mixed-effects model grouping vessels by imaging plane gave the same bias. The difference increased with the mean of the two measurements (slope 0.59, p < 0.001), reflecting the wider dispersion of ULM diameters.

\section{Discussion}

\noindent In this study, we corrected skull-induced aberrations in transcranial ULM with a beamformer based on Fermat's principle, in which a bulk delay and a pixel-wise apparent SoS are estimated from the coherence of the MB signals. On 78 acquisitions from 42 mice, the full correction improved all five ULM metrics at the mouse level, with larger gains in older mice with a thicker apparent skull.
\subsection{Contribution of Each Correction Step}

\noindent Correcting the bulk delay alone yielded modest gains. It improved the metrics in 56--76\% of the acquisitions, mostly in animals with a thick apparent skull. The full correction, which adds the pixel-wise apparent SoS, improved each metric in more acquisitions (65--99\%) and at the mouse level. The strong correlation between the bulk-delay gain and ST is partly expected by construction, since ST is derived from the estimated delay, whereas the gain of the pixel-wise SoS did not depend on ST. Whole-image gains were small, consistent with the local nature of the improvements (Figs. 3 and 4). At the cohort level, however, FRC improved in 12/13 acquisitions of the older Protocol 3 mice, consistent with larger aberrations through a thicker skull. Protocol 3 also differed from Protocol 1 in anesthesia, MB dose and injection route, and imaging site, so that this difference cannot be attributed to age alone.
\subsection{Duplicated Vessels and Global Metrics}

\noindent C-DAS showed the midline vessel of the 5-week-old mouse as two copies. In the 6-month-old mouse, C-DAS, Bulk Delay Correction, and both phase-screen methods showed duplicated vessels at three locations, including three parallel copies of the same vessel in ROI 3 (arrows in Figs. 3, 4, and 6). With the Fermat Beamformer, these copies were resolved as a single vessel or as vessels of distinct shapes. Such copies are expected when the delay law is inaccurate across the aperture, because the point-spread function then splits into lobes that can be localized as separate MBs. A duplicated vessel is present in both halves of the tracks used for the FRC, and its copies add tracks and occupied pixels, so the global FRC and saturation failed to detect it (in the older mouse, at most 3.2 \textmu{}m and 1.9 percentage points between the five methods). Quantifying these duplications across the cohort would require a structural criterion. The 6-month-old mouse had an ST similar to that of younger mice, so ST alone does not predict these artifacts.
\subsection{Large-Scale Studies and Comparison with Phase-Screen Methods}

\noindent The Fermat Beamformer estimates a global delay and a pixel-wise SoS map with two 1-D coherence searches. It needs less than 15 s per acquisition and no training data or forward model of the medium, so it can be applied retrospectively to large datasets such as ULMShare. On the acquisition shown in Fig. 4, the global metrics of the Fermat Beamformer were close to those of the CNN-based \cite{b26} and IPAC \cite{b27} methods, but only the Fermat Beamformer removed the duplicated vessels of ROI 3 (Fig. 6). Here, the phase-screen laws were estimated from MBs detected on the uncorrected images, i.e., where the image is least aberrated (Section III-F). A delay law fitted to a mislocated MB tends to refocus it at its detected position, because a lateral shift is equivalent to a linear phase ramp across the aperture, which the delay law absorbs. Phase-screen corrections can therefore retain or introduce mislocalization \cite{b31}. Per-element phases must also be unwrapped, which can fail when the delay between neighboring elements exceeds half a period (32~ns at 15.6~MHz). By contrast, the Fermat Beamformer requires no MB detection, and its grid search extracts no phase from the data, so it is not subject to aliasing between channels. It does not reposition targets, however (Section III-C), and cannot correct per-element residuals (Section V-D). Differences in the positioning of structures between methods are therefore possible, and establishing which is correct would require a histological comparison including these methods. A cohort-wide comparison with these methods is in progress.
\subsection{Limitations and Perspectives}

\noindent The method assigns a single delay and SoS per pixel and therefore cannot correct channel-dependent residual aberrations. Its single apparent SoS for transmit and receive is accurate for moderate incidence angles (Section II) but may degrade where skull curvature is pronounced. The two approaches could be combined: a phase screen estimated on the Fermat-corrected images \cite{b22} would face smaller residuals, with less biased MB detection and fewer unwrapping errors. Only receive beamforming was corrected. Transmit aberration correction \cite{b7,b25} and the sensitivity to the SVD clutter-filter threshold and to the MB concentration remain to be studied.

Validation against histology is limited by tissue deformation during processing and by differences in contrast and projection geometry. The positive diameter bias (+13.3 \textmu{}m) has several possible sources. ULM diameters are broadened by the localization uncertainty, typically of the order of $\lambda$/10 ($\sim$10 \textmu{}m here) \cite{b1,b2}, which increases where MBs overlap or aberrations persist. Histological processing, conversely, is known to shrink tissue and vessels. In vivo diameters may also be increased by the anesthesia (isoflurane is a vasodilator \cite{b46}), whereas histology measures fixed vessels. The bias ($\approx$$\lambda$/7) therefore reflects these combined effects rather than ULM alone. Finally, the agreement statistics come from only two animals.

\section{Conclusion}

\noindent We demonstrated that skull-induced aberrations in transcranial ULM can be corrected by estimating a bulk delay and a pixel-wise apparent speed of sound from the coherence of the MB signals, without a skull model. On 78 acquisitions from 42 mice, the correction improved all five ULM metrics at the mouse level, most markedly in older mice with a thicker apparent skull, and preserved the vascular geometry observed in histology. In a 6-month-old mouse, it removed duplicated vessels that the global metrics did not detect. Requiring less than 15 s per acquisition, the Fermat Beamformer could be applied routinely to large transcranial ULM datasets.

\section*{Acknowledgment}

Further support came from Mitacs, CONAHCYT, Insightec, and Healthy Brains, Healthy Lives, and computational resources from the Digital Research Alliance of Canada. Anthropic Claude (Claude Opus models) was used as a writing and coding assistant to write the statistical analysis and vessel-profile scripts, to assemble figures from panels produced by the authors' pipeline, and to restructure and copyedit author-written text. The beamforming, ULM processing, and histology pipelines were written by the authors, and no data were generated by the AI system. The authors reviewed and verified all AI-assisted text, code, and figures, and take full responsibility for the content of the article.

\clearpage


\section*{Supplementary material}

# Supplementary Material

## S-I. Fermat Beamformer for Virtual Sources

Section III-C gives the Fermat beamformer for plane waves (eqs. 8 and 9). The pixel depth is rescaled to $z_r = SoS(r)(z/c - t_0/2)$, which keeps the vertical travel time of each pixel, and the steering angle to $\alpha_r$, with $\sin \alpha_r = (SoS/c) \sin \alpha$, which keeps the horizontal slowness imposed by the transmit delays. The same principle applies to a virtual source: the transmit delays applied on the array are fixed by the scanner, and the source is moved, in the medium of apparent SoS, so that these delays keep the same slope (Snell’s law) and the same curvature at the center of the aperture.

Let $r_s = (x_s, z_s)$, with $z_s < 0$, be a virtual source at distance $\rho$ from the center of the aperture in the direction $\theta$ ($x_s = -\rho \sin \theta$, $z_s = -\rho \cos \theta$), with transmit delays $(\|r_e - r_s\| - d_s)/c$. The rescaled source $r_{s,r}$ is defined by

$$\sin \theta_r = \frac{SoS(\vec{r})}{c} \sin \theta, \; \rho_r = \frac{c}{SoS(\vec{r})} \rho \frac{\cos^2 \theta_r}{\cos^2 \theta} \tag{S1}$$

$$\vec{r}_{s,r} = -\rho_r (\sin \theta_r, \cos \theta_r), \; d_r = \min_e \left\| \vec{r}_e - \vec{r}_{s,r} \right\| \tag{S2}$$

and the delay of pixel $r = (x, z)$, rescaled to $r_r = (x, z_r)$, for element e is

$$\tau = t_{\text{lens}} + t_0 + \frac{\left\| \vec{r}_r - \vec{r}_{s,r} \right\| - d_r + \left\| \vec{r}_r - \vec{r}_e \right\|}{SoS(\vec{r})}, \; \vec{r}_r = (x, z_r) \tag{S3}$$

The curvature condition follows from the second derivative of the transmit delays along the array at its center: $\cos^2\theta/(c\rho)$ for the applied delays and $\cos^2\theta_r/(SoS \, \rho_r)$ for the rescaled source. For $\rho \rightarrow \infty$ ($\theta = \alpha$), (S1)–(S3) reduce to (8). For small $\theta$, the rescaled source is

$$\vec{r}_{s,r} \approx \left( x_s, \frac{z_s c}{SoS(\vec{r})} \right) \tag{S4}$$

i.e., the depth of the source is scaled by c/SoS, the inverse of the pixel-depth scaling. For $\theta = 0$, the delay of a pixel below the center of the aperture, received by the element facing it, is $t_{\text{lens}} + 2z/c$ for any SoS and $t_0$, as for plane waves: the apparent SoS changes the relative focusing but does not move the targets.

**Implementation.** The plane-wave data of this study were beamformed with a GPU virtual-source beamformer in which each plane wave is a source at 10 m in the steering direction and the rescaled source is $(x_s \, SoS/c, z_s)$. For plane waves, this mapping gives $\tan \alpha_r = (SoS/c) \tan \alpha$ instead of $\sin \alpha_r = (SoS/c) \sin \alpha$, a difference below 0.01° for $|\alpha| \leq 5°$, and the delays agree with (8) to within 1.6 ns (0.025 periods at 15.625 MHz) for SoS between 1500 and 1800 m/s. The current version of the beamformer places the rescaled source at $(x_s, z_s \, c/SoS)$, i.e., (S4), which has the same direction and therefore the same plane-wave limit: in

simulations with plane waves, both versions gave the same focusing. For diverging waves, (S4) improved the coherent gain by at most 0.03 and removed a displacement of one grid step (12 µm) at SoS = 1700 m/s.

# S-II. Supplementary Figure

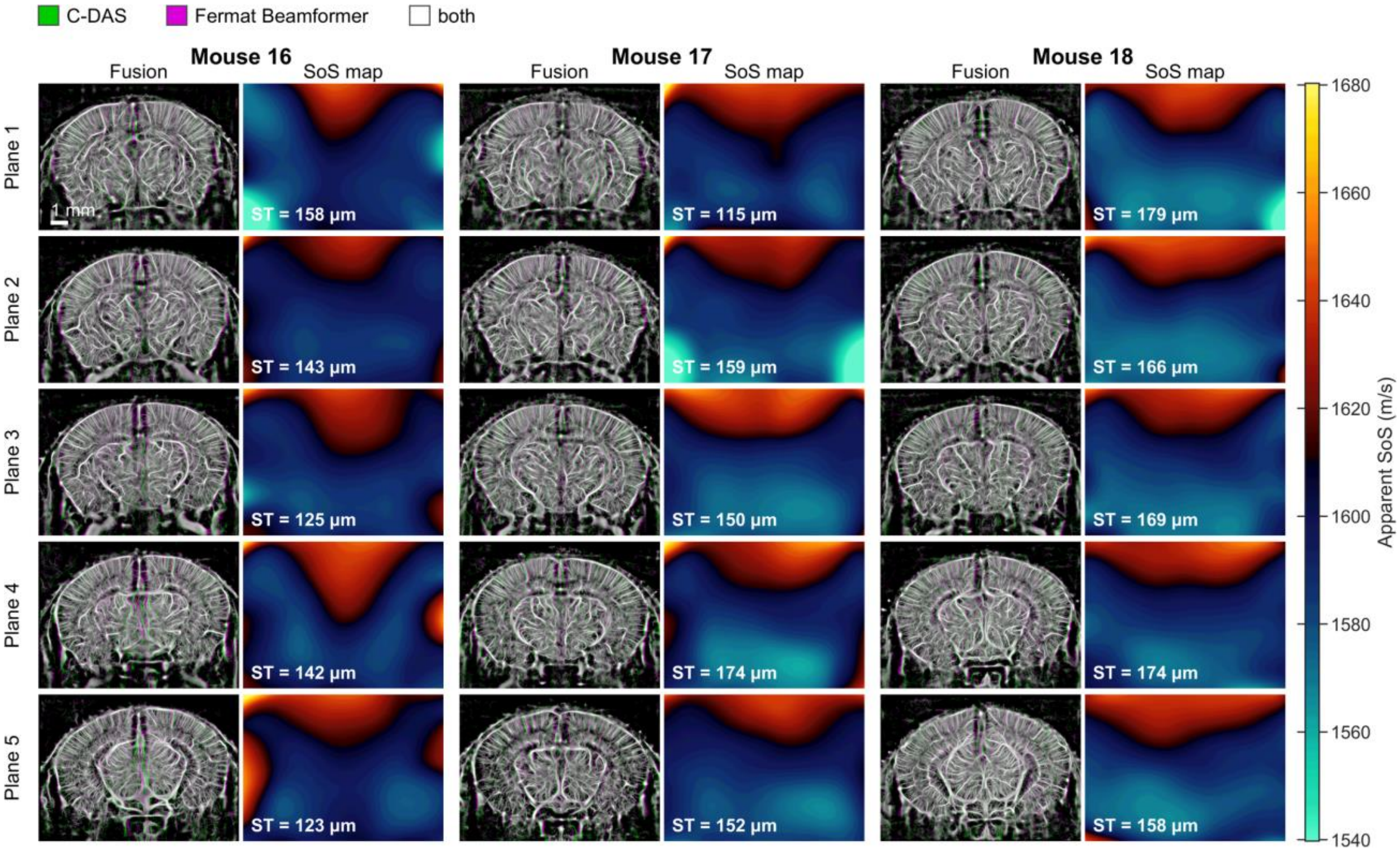


**Fig. S1.** Reproducibility across planes and animals (Protocol 1; mice 16–18; five coronal planes 0.5 mm apart; same acquisitions as Fig. 5). Images are shown over the field of view common to the 15 acquisitions. Fusion: color fusion of the C-DAS (green) and Fermat Beamformer (magenta) ULM images; white: structures present in both. SoS map: apparent SoS map estimated by the Fermat Beamformer. ST: apparent skull thickness (Eq. 13). Scale bar: 1 mm. Both ULM images are displayed with the same mapping (each scaled to its 99.5th percentile, gamma 0.6).


\end{document}